\documentclass[12pt]{spieman}
\usepackage{amsmath}
\usepackage{amsfonts}
\usepackage{amssymb}
\usepackage{graphicx}
\usepackage{tocloft}
\usepackage{booktabs}
\usepackage{color}
\usepackage{bm}
\usepackage{stfloats}
\usepackage{mathrsfs}
\usepackage{algorithmicx}
\usepackage{algorithm,algpseudocode}
\usepackage{pdflscape}
\usepackage{multirow}
\usepackage{array}
\usepackage{ragged2e}

\title{Disturbance-resistant macroscopic Fourier ptychographic imaging with spatially encoded synthetic aperture}

\author[1,2]{Qun Yuan}
\author[1,2,3]{Xingang Mou}
\author[1,2]{Chenze Han}
\author[1,2]{Jiahao Huang}
\author[1,2,3,*]{Jiaji Li}

\affil[1]{School of Mechanical and Electrical Engineering, Wuhan University of Technology, Wuhan, Hubei Province 430070, China}
\affil[2]{Ministry of Education Key Laboratory of Advanced Manufacturing Technology for High Performance Parts, Wuhan, Hubei Province 430070, China}
\affil[3]{Hubei Digital Manufacturing Key Laboratory, Wuhan, Hubei Province 430070, China}
\affil[*]{jiajili@whut.edu.cn}

\cftpagenumbersoff{figure}
\cftpagenumbersoff{table}

\begin{document}
\maketitle

{\noindent \footnotesize\textbf{Correspondence to:} Jiaji Li, \linkable{jiajili@whut.edu.cn}}

\begin{spacing}{1}

\begin{abstract}
We demonstrate a Disturbance-Resistant Macroscopic Fourier Ptychography (DR-MFP) framework that overcomes detector undersampling and acquisition-induced motion blur through integrated optical aperture modulation and adaptive reconstruction.
The system employs a motor-driven rotating double-slit aperture for spatial-frequency encoding, expanding spectral support through complementary directional measurements.
To ensure consistency in Fourier domain sampling under positional perturbations, a hybrid registration process can accurately compensate for inter-frame subpixel displacement by combining phase-correlation initialization and simulated annealing refinement.
An adaptive reconstruction algorithm incorporating photometric correction, spatial intensity constraints, and masked Wiener-regularized spectral updates then enforces data consistency while suppressing noise disturbance.
Evaluated on resolution patterns and natural scenes, DR‑MFP doubles the resolution to attain 49 $~\mu\text{m}$ resolvable features across a $34~\text{cm}^{2}$ field of view, while increasing the effective throughput 15‑fold from 5.5 to 80 million pixels.
These successful and innovative results demonstrate the strong potential of DR-MFP, which may promote a more widespread adoption of macroscopic computational imaging in the imaging community.

\end{abstract}


\section{Introduction}

The information throughput of a conventional optical imaging system is governed by its space--bandwidth product (SBP), creating a long-standing trade-off between spatial resolution and field of view \cite{lohmann1996space,park2021review,zhou2025high}.
In microscopy, high-throughput imaging platforms facilitate automated quantitative analyses across large cellular populations and support applications in personalized genomics, drug screening, and clinical cancer diagnostics \cite{park2018quantitative,zheng2021concept,li2022transport}.
Beyond the microscale regime of biomedical inspection, balancing resolution and field of view is also important in macroscale applications \cite{gao2022resolution,zhang2022end,cui2024uniform}.
In fields such as remote sensing, far-field imaging, and industrial nondestructive testing, capturing fine structural details over expansive target areas is important \cite{nir2019possible,sun2024image,tang2023highly,wang2020computational}.

Fourier ptychographic microscopy (FPM) is a high-throughput computational imaging technique that alleviates the conventional trade-off between resolution and field of view \cite{zheng2013wide,tian2014multiplexed}.
It synthesizes an increased effective numerical aperture by calculation over an expanded field of view without requiring lateral scanning of the sample.
By acquiring multiple low-resolution intensity measurement data with partially overlapping Fourier spectrum and iteratively stitching these data in the frequency domain, Fourier ptychographic imaging technique can synthetically increase the effective numerical aperture and reconstruct high-resolution images that exceed the inherent resolution of the imaging system \cite{jiang2023spatial,chen2025uncertainty}.
Substantial progress has been achieved in aberration correction, acquisition acceleration, and reconstruction algorithms since its emergence \cite{zhou2023aberration,sun2023unsupervised,wu2025wavelet,zhang2025whole}, and also significant advancements have been proposed across different sides, including  pupil-function recovery and system calibration \cite{liu2024transformed}, multiplexed coded illumination \cite{zheng2024single}, multimodal and hybrid imaging capabilities \cite{chae2026pupil}, and quantitative imaging based on diffraction tomography and synthetic-aperture illumination \cite{li2018quantitative,li2019high,li2025mpis}.
Related computational imaging concepts have also evolved in parallel, including aberration-corrected imaging \cite{xu2025adaptive} and light-field microscopy \cite{chen2020design}, which exploit light-field sampling and computational reconstruction to improve volumetric imaging quality and acquisition efficiency.

In addition to its traditional microscopic foundations, Fourier ptychography has been extended to macroscopic and far-field imaging applications to increase imaging throughput \cite{you2025solid,wu2022resolution}.
This development spans early aperture-scanning setups for digital refocusing \cite{zhang2021fast,guo2021bypassing} and synthetic-aperture visible imaging at extended ranges \cite{song2022synthetic}, as well as recent reflective systems and meter-scale implementations for imaging at long standoff distances \cite{yang2022experimental,wang2022snapshot,zhou2025turbfpnet}.
Parallel to these algorithmic advances, hardware-level coded aperture imaging has emerged as an effective paradigm for enhancing information acquisition efficiency \cite{don2016compressive,jiang2021resolution,liu2021coded,liang2020punching}.
By utilizing anisotropic pupils and structured slit modulations, recent computational frameworks have integrated coded masks into synthetic-aperture systems to optimize directional frequency responses and alleviate sampling-limited bottlenecks \cite{desai2024resolution}.

Despite progress made in macroscopic Fourier ptychography, the existing framework remains sensitive to the coupling effects of low sampling efficiency and dynamic environmental disturbances in practical far-field acquisition \cite{tang2026toward,jiang2023long}.
Far-field imaging still suffers from both physical constraints of the spatial frequency cutoff related to the diffraction limit of the optical imaging system and the digital discrete sampling rate defined by the pixel size of detector.
In cases where the Nyquist frequency of the detector is lower than the optical imaging bandwidth, the captured raw intensity is fundamentally low-resolution and degraded by spectral aliasing, which inevitably erodes high-frequency object details.
In addition, practical experiments introduce dynamic perturbations, including mechanical vibration, atmospheric turbulence, and subpixel target motion, which can induce time-varying phase fluctuations and inter-frame displacements \cite{jiang2023long}.
These disturbances disrupt the spatial consistency required for Fourier-domain stitching and can degrade reconstruction when calibration models assume static errors \cite{guizar2008efficient}.
Consequently, simultaneously compensating for dynamic disturbances and mitigating spectral aliasing remains an important challenge.

In this work, we develop a Disturbance-Resistant Macroscopic Fourier Ptychography (DR-MFP) framework which integrates optical aperture modulation with a computational registration and reconstruction pipeline.
A spatial-encoding approach is implemented using a motor-driven rotating double-slit aperture, which provides complementary directional frequency measurements and enlarges the reconstruction spectral support.
The hybrid registration scheme combines frequency-domain phase correlation with simulated-annealing refinement to compensate for inter-frame displacement and improve Fourier-domain sampling consistency.
The registered measurements are then processed by an adaptive hybrid iterative reconstruction method that incorporates photometric correction, Wiener-based spectral recovery, and adaptive spectral weighting to enforce data consistency while limiting noise amplification.
Simulations and experiments evaluate the performance of the proposed DR-MFP framework based on both the USAF resolution pattern and the real natural scene, respectively.
The DR-MFP achieves an imaging resolution of $49~\mu\text{m}$ in a high-resolution reconstructed image with a field of view of $34~\text{cm}^{2}$ at a working distance of approximately $0.5$~m.
The system increased its imaging throughput from 5.5 to 80 million pixels, achieving a 15-fold rise in throughput and a 2-fold improvement in spatial imaging resolution (Group 2 Element 3 to Group 3 Element 3 on the standard 1951 USAF resolution target), while maintaining the original field of view.
Experiments with multiple target structures further showed improved detail recovery under the tested mechanical vibrations and introduced subpixel displacements.
These successful and innovative results demonstrate the strong potential of DR-MFP, which may promote a more widespread adoption of macroscopic computational imaging in the imaging community.

\section{Method}
\subsection{Principle}
\begin{figure}[!b]
    \centering
    \includegraphics[width=1\textwidth]{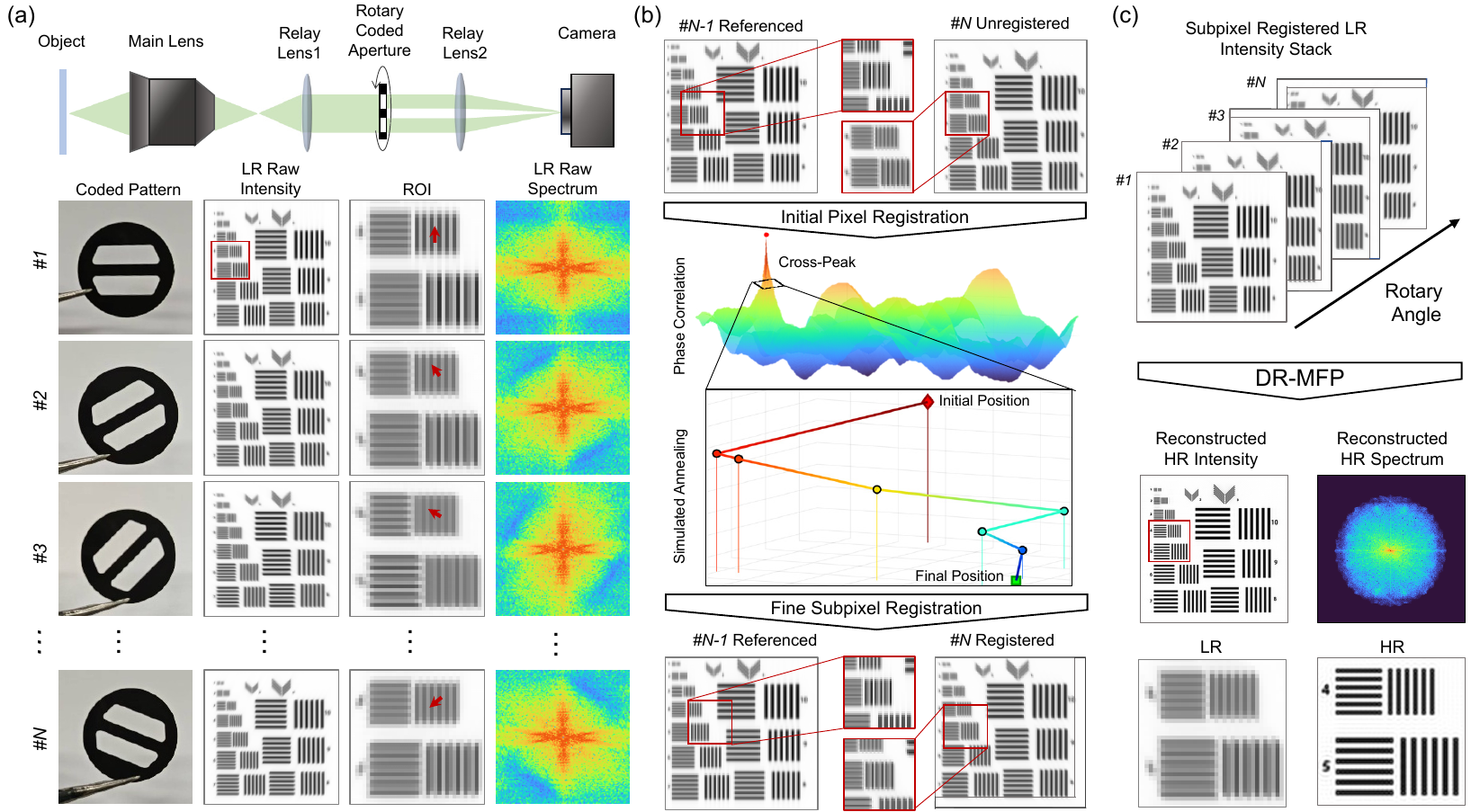}
    \caption{Overview of DR-MFP acquisition, registration, and reconstruction.
    (a) Optical layout with a rotating double-slit coded aperture, with representative orientation-encoded low-resolution measurements and Fourier spectra for aperture states \#1 to \#N.
    (b) Hybrid registration of an unregistered measurement to a reference measurement. Phase correlation estimates the integer-pixel displacement, and simulated annealing refines the estimate to subpixel precision.
    (c) The registered measurement stack is ordered by aperture angle and reconstructed by DR-MFP to obtain the high-resolution intensity and synthesized spectrum.}
    \label{Fig1}
\end{figure}

Figure~\ref{Fig1} illustrates the framework integrating coded-aperture acquisition, disturbance-aware registration, and iterative reconstruction into a unified imaging process.
A motorized rotary double-slit coded aperture is positioned between two relay lenses within the imaging system.
By rotating the aperture through a sequence of predefined azimuthal angles, multiple low-resolution measurements are recorded under different modulation states.
Compared with conventional circular-aperture imaging systems, the rotational coded-aperture modulation introduces orientation-dependent measurement diversity and provides complementary information for computational reconstruction.
The resulting image sequence contains complementary directionally encoded information that supports subsequent spectral synthesis and image recovery, as shown in Fig.~\ref{Fig1}(a).

To compensate for image displacement caused by mechanical vibration and environmental disturbances during acquisition, a hybrid registration strategy featuring initial pixel registration and fine subpixel registration is incorporated into the reconstruction pipeline.
As shown in Fig.~\ref{Fig1}(b), the initial spatial consistency is established through phase correlation peak matching, which is further refined via a simulated annealing algorithm to achieve subpixel accuracy.
This procedure reduces reconstruction degradation induced by inter-frame displacements.
The aligned measurements, organized as a subpixel-registered low-resolution intensity stack sorted by rotary angle, are then incorporated into the DR-MFP reconstruction framework, as illustrated in Fig.~\ref{Fig1}(c).
In the reconstruction process, spatial-domain intensity consistency and frequency-domain constraints are alternately enforced to progressively improve reconstruction fidelity.
Through repeated iterative updates, spatial-frequency information beyond the native sampling limit of a single measurement is gradually recovered, yielding a high-resolution intensity reconstruction and synthesized spectrum with enhanced detail recovery.

\subsection{Forward Modeling}

For a linear shift-invariant incoherent imaging system, the captured intensity is formed by convolving the object intensity with the system point spread function (PSF), followed by discrete spatial sampling at the detector plane.
The resolution of the captured intensity image is governed by the corresponding PSF, with the achievable limit determined by both the cutoff frequency of the optical transfer function (OTF) and the detector pixel size. Conventional circular apertures possess rotational symmetry, yielding an isotropic PSF and OTF with diffraction-limited spectral passbands.
Consequently, spatial-frequency components outside the optical cutoff are not transmitted, imposing a fundamental barrier on resolution.
On the other side, the sampling limitation of pixel size becomes particularly relevant in far-field scenarios where the detector Nyquist frequency falls below the optical bandwidth.
Under these undersampled conditions, low-resolution images captured through conventional circular apertures exhibit blur and spectral aliasing that obscure high-frequency details.
Coded-aperture optical imaging modulates these limitations by introducing structured pupil modulation, and the coded aperture strategy can support spatial frequency component recovery beyond the inherent sampling resolution limitations of a single measurement by reshaping the system frequency response and increasing measurement diversity \cite{don2016compressive,desai2024resolution,liu2021coded}.

For incoherent imaging under the $i$th coded-aperture orientation, the intensity image is given by $I_i(\mathbf{r})=O(\mathbf{r})\otimes h_i(\mathbf{r})$, where $O(\mathbf{r})$ denotes the object intensity distribution, $h_i(\mathbf{r})$ is the orientation-dependent system PSF, and $\otimes$ denotes two-dimensional convolution.
Applying the Fourier transform gives $\hat{I}_i(\mathbf{u})=\hat{O}(\mathbf{u})H_i(\mathbf{u})$, where $\hat{O}(\mathbf{u})$ denotes the object spectrum and $H_i(\mathbf{u})$ is the OTF corresponding to the $i$th aperture orientation.
The corresponding OTF $H_i(\mathbf{u})$ is the normalized autocorrelation of the orientation-dependent pupil function $P_i(\mathbf{u})$.
In the forward DR-MFP imaging model, the coded aperture is rotated through $N$ discrete orientations, producing the direction-dependent PSFs $h_i(\mathbf{r})$ and OTFs $H_i(\mathbf{u})$ for $i=1,\dots,N$.
The orientation-modulated spectra are then converted into the captured low-resolution intensity images through the imaging pipeline.
During the raw intensity image acquisition, the imaging system can be subjected to dynamic disturbances such as mechanical vibration and target motion.
These instabilities introduce time-varying spatial displacements into the forward model and disrupt the acquisition of low-resolution intensity distribution.
Also, the spectral aliasing in raw intensity measurement is introduced due to the failure of the detector sampling rate to meet the optical bandwidth requirements.
The captured low-resolution intensity sequence therefore contains both structural spectral encoding and displacement errors \cite{desai2024resolution,liu2021coded}.
Combining measurements acquired at multiple overlapping aperture orientations enlarges the effective spectral support through a spatially encoded synthetic aperture and provides the measurement diversity used for subpixel registration and synthetic-aperture reconstruction \cite{desai2024resolution}.

\subsection{Iterative reconstruction}

\begin{figure}[!b]
    \centering
    \includegraphics[width=0.9\textwidth]{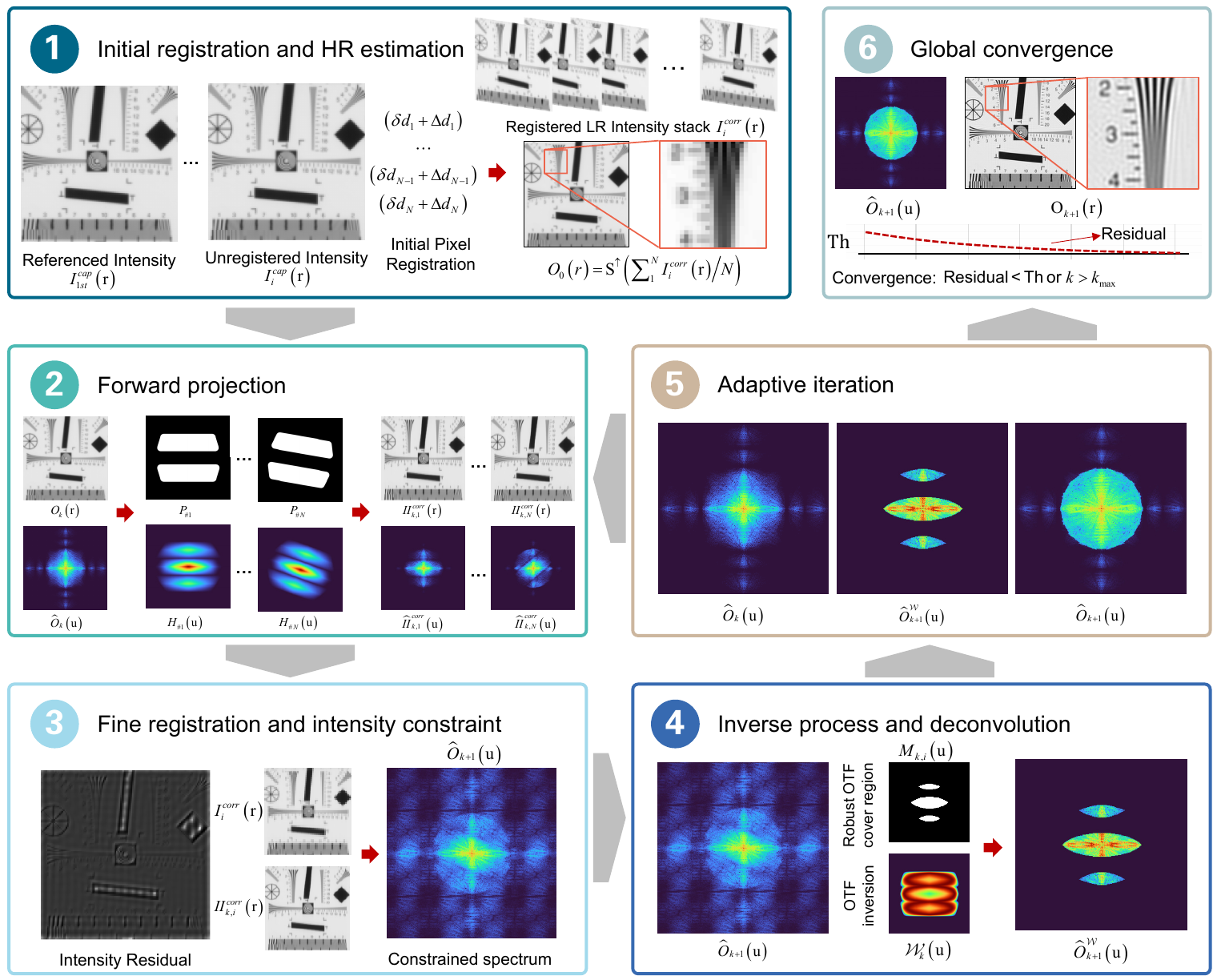}
    \caption{Iterative reconstruction of DR-MFP. The measurements are registered to estimate a high-resolution image, which is forward-projected through the orientation-dependent optical transfer functions. Simulated annealing refines the registration under a spatial-domain intensity constraint. The estimate is inverse-propagated and deconvolved within the reliable optical-transfer-function support, followed by adaptive spectral updating and convergence evaluation. Iteration terminates when the normalized residual falls below the prescribed threshold or the maximum iteration number is reached.}
    \label{Fig2}
\end{figure}

The reconstruction process of DR-MFP follows the intensity-based iterative constraint strategy of conventional Fourier ptychographic imaging.
It alternately imposes spatial-domain intensity consistency and frequency-domain support constraints during reconstruction.
Figure~\ref{Fig2} illustrates the iterative reconstruction workflow for DR-MFP.
Because the double-slit aperture exhibits $\pi$ rotational symmetry, the system acquires $N$ low-resolution frames at uniform angular increments over the range from 0 to $\pi$, and the corresponding transfer functions are derived from the angularly encoded aperture patterns.
This angular range provides complementary spectral information over the distinct aperture orientations and encodes anisotropic spatial-frequency components into the raw intensity measurements.

However, in practical far-field imaging, disturbances such as mechanical vibration and target motion introduce inter-frame spatial displacements that disrupt the consistency required for spectral stitching and can cause reconstruction artifacts.
To mitigate this degradation, we perform coarse-to-fine hybrid subpixel registration before iterative reconstruction.
The first captured frame is designated as the reference $I_{1st}^{cap}$, and all subsequent frames $I_i^{cap}$ for $i=2,\dots,N$ are aligned to it.
The alignment starts by estimating a coarse integer-pixel displacement $\delta\mathbf{d}_i$ via frequency-domain phase correlation between each intensity image $I_i^{cap}$ and the reference frame $I_{1st}^{cap}$ \cite{guizar2008efficient,reddy1996fft}.
While local upsampling around the correlation peak provides preliminary subpixel refinement, spectral aliasing can perturb the correlation landscape and increase sensitivity to local minima.
We therefore employ simulated annealing to refine the initial estimate by searching for a subpixel correction $\Delta \mathbf{d}_i$ that reduces the intensity residual.
Applying the refined registration parameters $\delta\mathbf{d}_i+\Delta\mathbf{d}_i$ to all acquired frames yields a set of registered low-resolution intensity measurements $\{I_i^{corr}(\mathbf{r})\}_{i=1}^{N}$.
These data are spatially aligned and can serve as intensity constraints for the subsequent iterative reconstruction process.

The high-resolution initial guess $O_{0}(\mathbf{r})$ is obtained by pixel-aligned averaging over the registered frames.
At each iteration $k$, the angular measurement sequence is randomly shuffled to reduce order-dependent bias during sequential updates.
For orientation $i$, the current spectrum $\hat{O}_{k}(\mathbf{u})$ is propagated through the angle-dependent OTF $H_{i}(\mathbf{u})$, mapped to the spatial domain using the inverse Fourier transform $\mathscr{F}^{-1}$, and downsampled to the measurement scale, yielding $II_{k,i}(\mathbf{r}) = \mathbf{S}^{\downarrow}\{|\mathscr{F}^{-1}\{\hat{O}_{k}(\mathbf{u}) H_{i}(\mathbf{u})\}|\}$.
To compensate for residual discrepancies as the high-resolution estimate evolves, simulated-annealing subpixel registration aligns this forward projection with the corresponding registered measurement $I_i^{corr}(\mathbf{r})$, yielding the corrected forward-projection intensity ${II}_{k,i}^{corr}(\mathbf{r})$.
The object estimate is then updated using the multiplicative intensity ratio between $I_i^{corr}(\mathbf{r})$ and ${II}_{k,i}^{corr}(\mathbf{r})$:
\begin{equation}
O_{k+1}(\mathbf{r}) = \mathscr{F}^{-1}\!\left\{\hat{O}_{k}(\mathbf{u}) \cdot H_{i}(\mathbf{u})\right\} \cdot \mathbf{S}^{\uparrow}\!\left\{ \frac{I_i^{corr}(\mathbf{r})}{{II}_{k,i}^{corr}(\mathbf{r}) + \varepsilon} \right\},
\end{equation}
where $\mathbf{S}^{\downarrow}\{\cdot\}$ and $\mathbf{S}^{\uparrow}\{\cdot\}$ denote the downsampling and upsampling operators, respectively, and $\varepsilon$ is a small positive regularization constant.

After spatial-domain intensity correction, $O_{k+1}(\mathbf{r})$ is Fourier transformed for the spectral update.
The adaptive Wiener filter $\mathcal{W}_{k}(\mathbf{u})$ is calculated from $H_i(\mathbf{u})$.
A frequency is treated as valid when $|H_i(\mathbf{u})|>\gamma_k$.
Accordingly, $M_{k,i}(\mathbf{u})$ equals 1 in the valid OTF region and 0 elsewhere. The frequency-domain update is:
\begin{equation}
\hat{O}_{k+1}(\mathbf{u}) = \hat{O}_{k}(\mathbf{u}) + \eta_{k} \cdot M_{k,\,i}(\mathbf{u}) \cdot \left[ \mathscr{F}\left\{ O_{k+1} \right\}(\mathbf{u}) \cdot \mathcal{W}_{k}(\mathbf{u}) - \hat{O}_{k}(\mathbf{u}) \right],
\end{equation}
where $\eta_k\in[0,1]$ is the adaptive mixing parameter. Within the valid OTF region, Eq.~(2) blends the previous spectrum with the Wiener-deconvolved estimate. Outside this region, $M_{k,i}(\mathbf{u})=0$, so the update term vanishes and the previous spectrum remains unchanged. This update is repeated for each aperture orientation in the randomly ordered sequence.
Convergence is evaluated using the residual between the captured low-resolution measurements and their forward projections. Iteration terminates when the prescribed residual criterion is satisfied or when $k$ reaches the maximum iteration number $k_{\max}$.

\section{System Setup and Parameters}

\begin{figure}[!b]
    \centering
    \includegraphics[width=0.9 \textwidth]{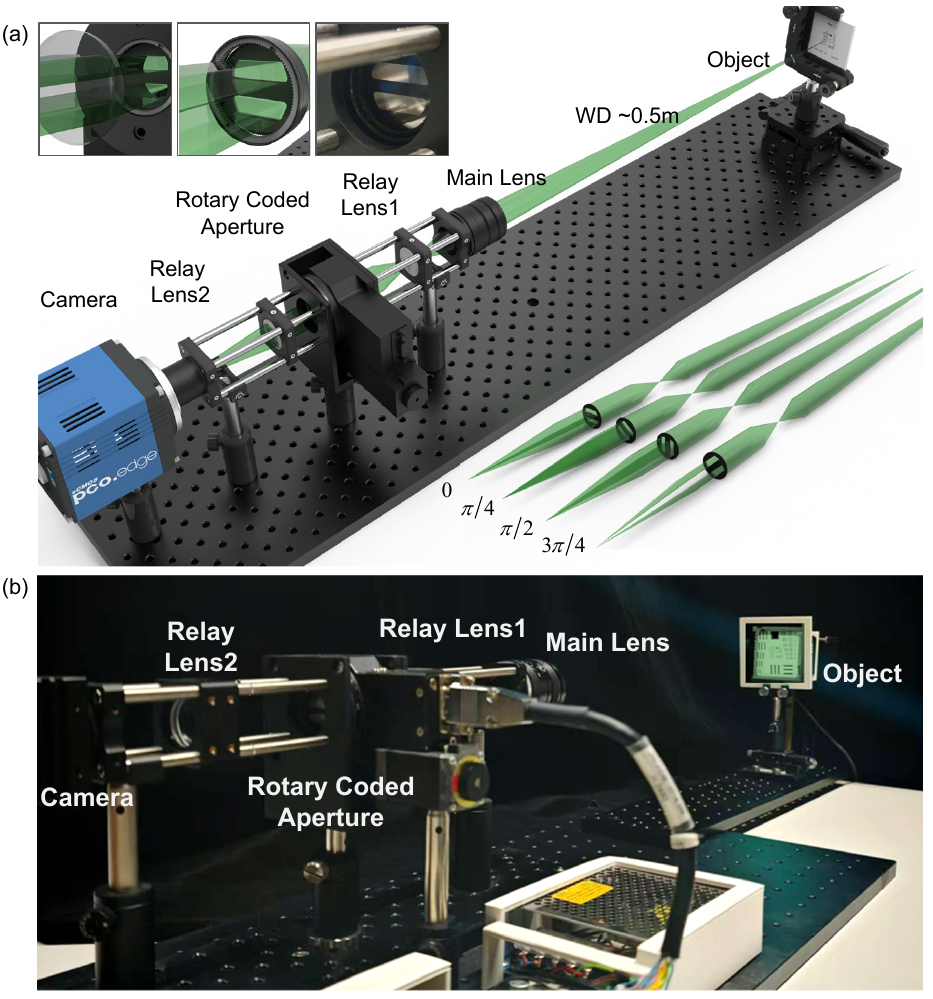}
    \caption{Experimental configuration of the DR-MFP system.
    (a) Three-dimensional optical path from an object at a working distance of approximately $0.5$~m through the main and relay lenses, rotating double-slit coded aperture, and camera. Insets show the coded-aperture module and aperture orientations of $0$, $\pi/4$, $\pi/2$, and $3\pi/4$.
    (b) Photograph of the physical setup, including the optical components and motorized aperture module.}
    \label{Fig3}
\end{figure}

As illustrated in Fig.~\ref{Fig3}, the DR-MFP experimental configuration is based on a 4$f$ optical system with a motorized rotating coded aperture for pupil modulation.
Figure~\ref{Fig3}(a) presents a three-dimensional rendering of the optical hardware, including the light-propagation path and aperture orientations, whereas Fig.~\ref{Fig3}(b) shows a photograph of the DR-MFP system.
The setup comprises a main imaging lens and an extended relay path, with a custom-built double-slit mask placed at the intermediate Fourier plane between the two relay lenses.
The double-slit mask is driven by a motorized rotary stage for angular scanning. Camera acquisition is synchronized with the stage rotation, and the resulting low-resolution intensity frames are ordered by aperture angle.
The object is placed at a working distance of approximately $0.5$~m from the main lens. Each experimental dataset contains 18 intensity frames acquired by a scientific CMOS (sCMOS) camera (PCO.edge, $2560 \times 2160$ pixels, $6.5\,\mu\text{m}$ pixel pitch).
All image processing and reconstruction computations were performed on a workstation equipped with an Intel Core i9-10980X CPU and an NVIDIA GeForce RTX 3090 GPU.

\section{Results}

\subsection{Simulation}

\begin{figure}[!b]
    \centering
    \includegraphics[width=1\textwidth]{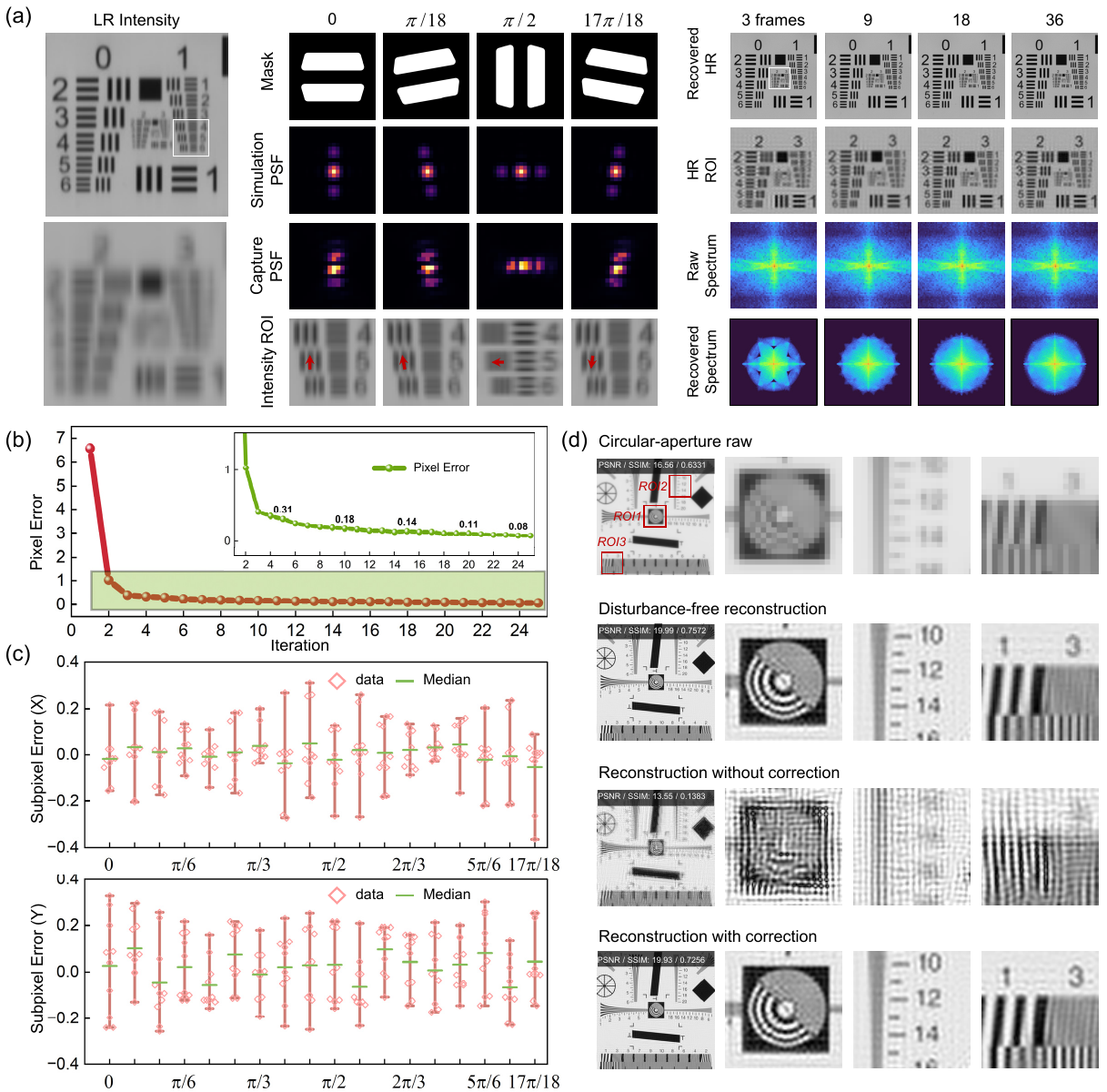}
    \caption{Simulation-based assessment of DR-MFP under angular undersampling and subpixel displacement.
(a) Rotated double-slit masks, simulated and measured point-spread functions, and low-resolution measurements and reconstructions from 3 to 36 angular measurements, together with enlarged ROIs and synthesized spectra.
    (b) Global subpixel position error during fine registration. The inset enlarges later iterations.
    (c) Residual x- and y-direction registration errors across aperture orientations. Diamonds denote individual errors, and horizontal lines mark the medians.
(d) Comparison of the raw circular-aperture measurement, the offset-free reconstruction, and reconstructions with offset before and after registration, together with the corresponding PSNR and SSIM values.}
    \label{Fig4}
\end{figure}

To evaluate the capability of the proposed DR-MFP framework under dynamic perturbations, we used random subpixel motion disturbance and different amounts of low-resolution intensity dataset within the framework of macroscopic Fourier ptychographic imaging with spatially encoded synthetic aperture.
Independent horizontal and vertical displacements following uniform distributions were added to low-resolution sequences to simulate motion during acquisition, while spectral downsampling mimicked physical detector constraints.
As shown in Fig.~\ref{Fig4}(a), the measured and simulated PSFs exhibit similar orientation-dependent patterns across the displayed aperture states, supporting the optical modulation model.
We evaluated performance across 3 to 36 low-resolution frame acquisitions covering the full $\pi$ angular interval.
As the frame count increases from 3 to 18, the recovered spectral support expands together with improvements in the reconstructed image.
Increasing the frame count further to 36 produces little additional visual improvement in this simulation. Accordingly, 18 angular measurements were used as a practical trade-off between spectral coverage and computational cost.

Figures~\ref{Fig4}(b) and (c) characterize the convergence and residual errors of the subpixel registration strategy, respectively.
Figure~\ref{Fig4}(b) shows that the global subpixel position error decreases rapidly during the initial iterations and then converges to a low, stable value.
The residual registration errors from ten random initializations in the x and y directions across the sampled aperture orientations are summarized in Fig.~\ref{Fig4}(c), with their median values remaining close to zero.
Representative reconstructions in Fig.~\ref{Fig4}(d) highlight the necessity of this alignment.
The raw circular-aperture measurement exhibits undersampling blur with a PSNR of 16.56 dB, whereas reconstruction with uncorrected motion contains spectral-stitching artifacts and yields a PSNR of 13.55 dB and an SSIM of 0.1383. After registration, DR-MFP reduces the inter-frame displacement artifacts.
The registered reconstruction yields a PSNR of 19.93 dB and an SSIM of 0.7256, compared with 19.99 dB and 0.7572 for the perturbation-free reference.

\begin{figure}[!t]
    \centering
    \includegraphics[width=1\textwidth]{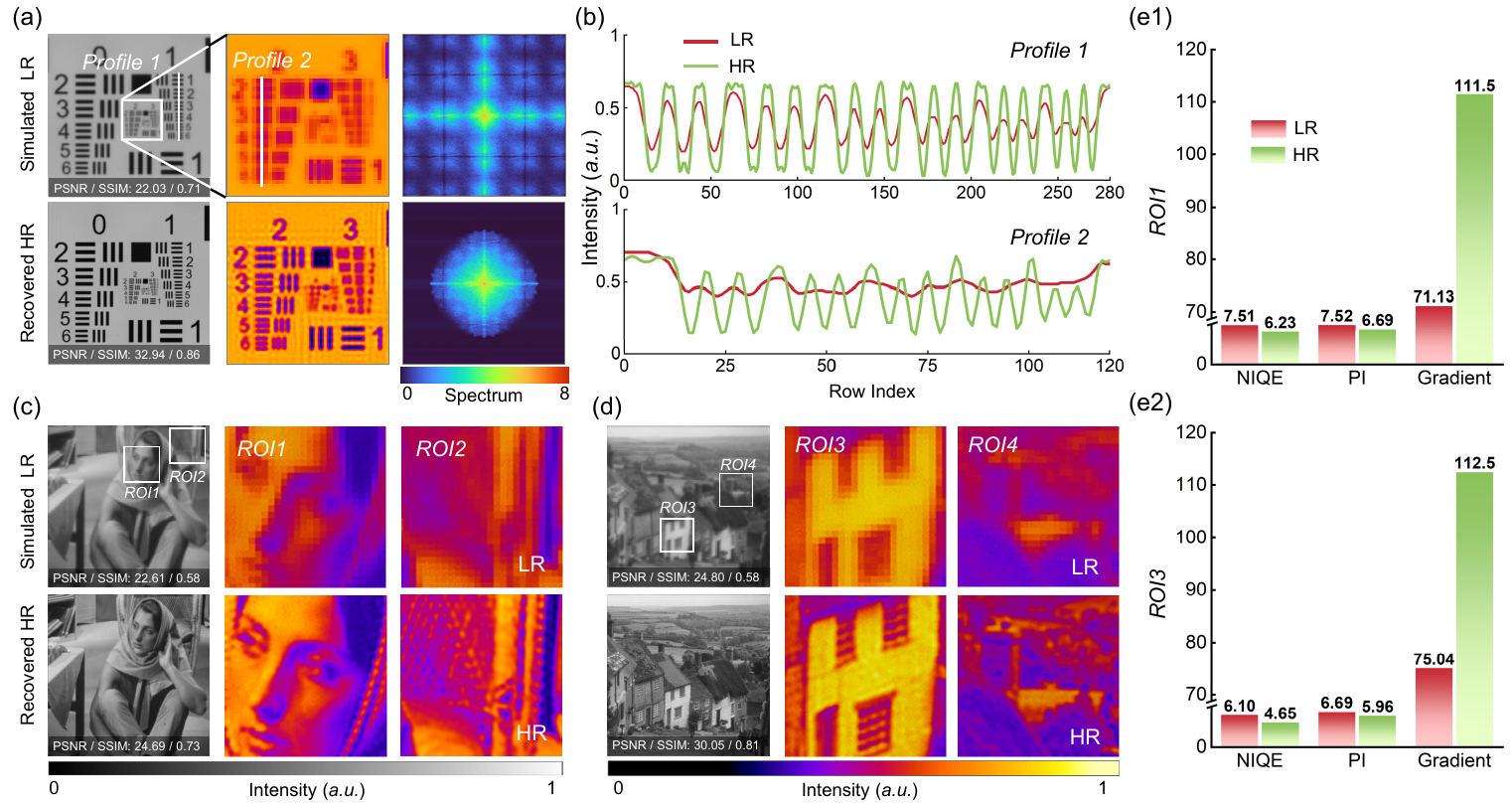}
    \caption{Reconstruction performance for a resolution target and test images.
    (a) Simulated low-resolution measurement and high-resolution reconstruction of the USAF 1951 target, with enlarged ROIs and spectra.
    (b) Intensity profiles along Profiles 1 and 2. Red and green denote the low- and high-resolution results, respectively.
    (c,d) Low- and high-resolution results for the test images, with enlarged ROIs and PSNR and SSIM values.
    (e1,e2) NIQE, PI, and average gradient for ROI 1 in (c) and ROI 3 in (d). Lower NIQE and PI and higher average gradient indicate improved no-reference image quality.}
    \label{Fig5}
\end{figure}

The performance of DR-MFP across different image structures was further examined using the USAF 1951 resolution target and natural images, as illustrated in Fig.~\ref{Fig5}.
For the resolution target [Fig.~\ref{Fig5}(a)], the recovered spectrum extends beyond the native passband of a single low-resolution measurement, and fine element patterns that are unresolved in the raw frame become visible in the reconstruction.
Extracted intensity profiles [Fig.~\ref{Fig5}(b)] demonstrate higher modulation depth and sharper edge contrast in the reconstructed high-resolution output.
Similarly, the natural-image reconstructions [Fig.~\ref{Fig5}(c,d)] show improved visibility of textures, facial details, and structural elements while retaining the overall intensity distribution.
Quantitative evaluation metrics, including the Natural Image Quality Evaluator (NIQE) \cite{mittal2012making} and Perception Index (PI) \cite{li2024noise}, are used for the quantitative validation of the improvement in resolution and image quality in Fig.~\ref{Fig5}(e1-e2).
In the cropped ROI of DR-MFP reconstruction, the decrease in NIQE values indicates an improvement in the no-reference image quality score for these regions (e.g., the NIQE value of ROI 1 decreased from 7.51 to 6.23, and the NIQE value of ROI 3 decreased from 6.10 to 4.65).
The average gradient increases by approximately 50\% in the displayed examples (from 71.13 to 111.5 for ROI 1 and from 75.04 to 112.5 for ROI 3), supporting improved recovery of local structural variations in the tested images.

\subsection{Experiment}

To further verify the success of the proposed DR-MFP, experimental verification was conducted on two control samples (USAF 1951 resolution target and Siemens star target) under dynamic acquisition conditions.
A complete dataset contains 18 low-resolution intensity images, with each frame having a pixel resolution of $2560\times2160$ over an imaging field of view of $63.2~\text{mm}\times53.3~\text{mm}$, corresponding to measurements at 18 oriented coded apertures.
Each acquired intensity image exhibits the combined effects of random mechanical vibrations of the rotary table and artificially introduced subpixel displacements, and the resulting inter-frame misalignment provides a practical test for the combined registration and reconstruction process.

\begin{figure}[!b]
    \centering
    \includegraphics[width=1\textwidth]{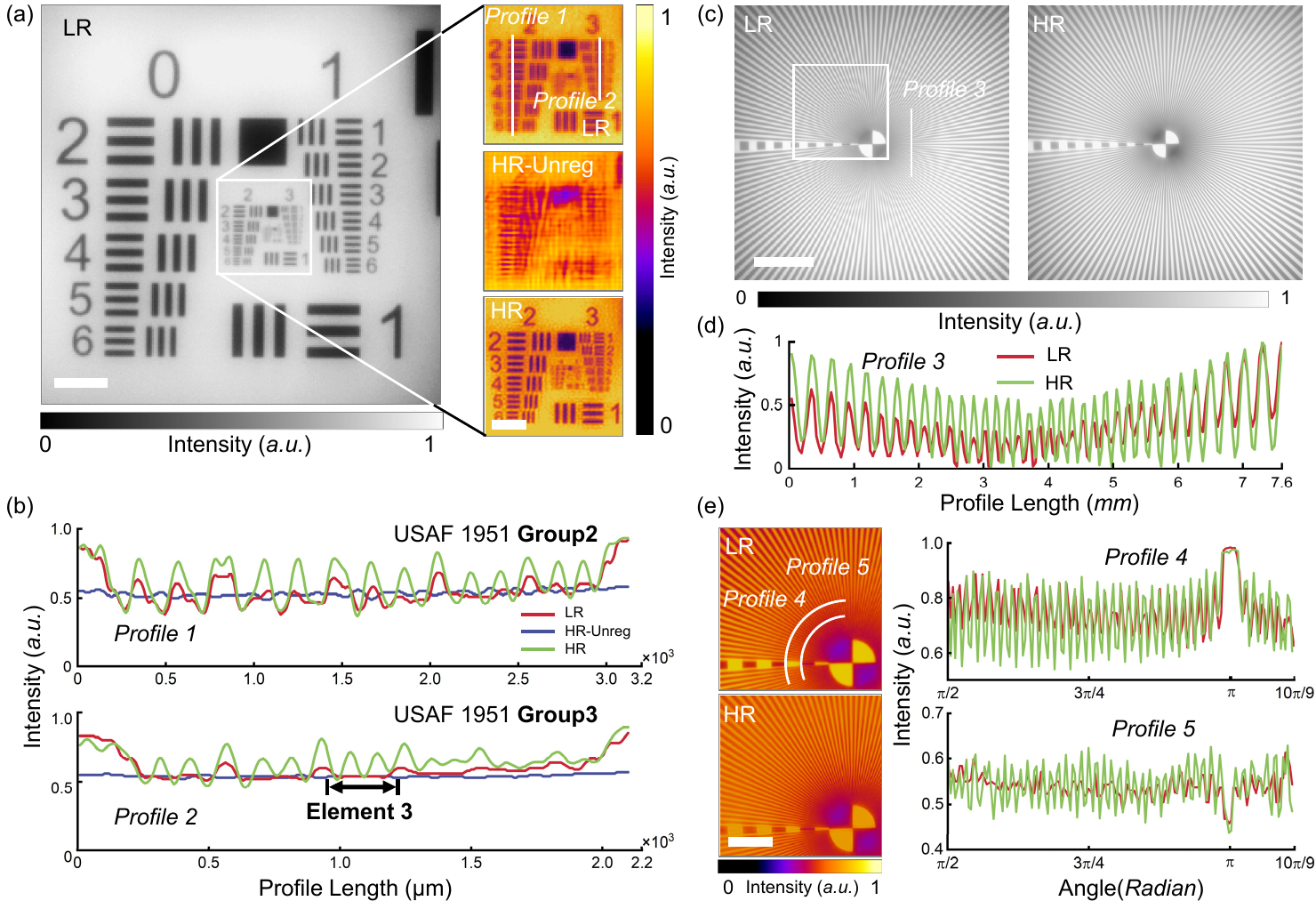}
    \caption{Experimental resolution assessment using USAF 1951 and Siemens star targets.
    (a) USAF 1951 full-field measurement and normalized-intensity regions comparing the low-resolution, unregistered, and registered reconstructions. Marked profiles identify the analyzed regions.
    (b) Intensity profiles for the three conditions. The minimum line widths are $99.2~\mu\text{m}$ and $49.6~\mu\text{m}$ for the low-resolution and registered results, respectively.
    (c,d) Low- and high-resolution Siemens star images and profile intensities. (e) Magnified regions and angular traces along representative profiles.
    Scale bars: (a,c) 2.5 $mm$ and (ROIs of a,e) 1 $mm$.}
    \label{Fig6}
\end{figure}

Figure~\ref{Fig6}(a) evaluates DR-MFP using a USAF 1951 resolution target and compares the low-resolution measurement, high-resolution reconstruction without registration, and registered high-resolution reconstruction in the selected regions of interest.
The low-resolution image resolves features only up to Group 2, Element 3, corresponding to a minimum line width of $99~\mu\text{m}$, whereas the high-resolution reconstruction without registration contains pronounced artifacts associated with uncompensated inter-frame shifts and inconsistent spectral stitching.
After registration, the high-resolution reconstruction resolves Group 3, Element 3, corresponding to a minimum line width of $49~\mu\text{m}$ and a twofold increase in resolvable spatial frequency relative to the low-resolution measurement.
The intensity traces in Fig.~\ref{Fig6}(b), extracted along Profile 1 in Group 2 and Profile 2 in Group 3, show stronger modulation in the registered high-resolution reconstruction and distinct separation of the Group 3, Element 3 features.

A Siemens star target was used to assess the recovery of directional structures over multiple orientations, as shown in Fig.~\ref{Fig6}(c)--(e).
Compared with the low-resolution measurement, the high-resolution reconstruction preserves more distinct radial spokes in the central region. The cross-sectional intensity trace along Profile 3 in Fig.~\ref{Fig6}(d) exhibits stronger oscillations after reconstruction, indicating increased modulation of the closely spaced spokes.
Figure~\ref{Fig6}(e) further compares the low- and high-resolution results along the concentric arcs denoted by Profiles 4 and 5, sampled from $\pi/2$ to $10\pi/9$ radians at radii of 1 $mm$ and 1.5 $mm$, respectively.
Across the displayed angular interval, the high-resolution traces retain greater modulation and the reconstructed image maintains continuous spoke patterns within the selected region.

\begin{figure}[!ht]
    \centering
    \includegraphics[width=1\textwidth]{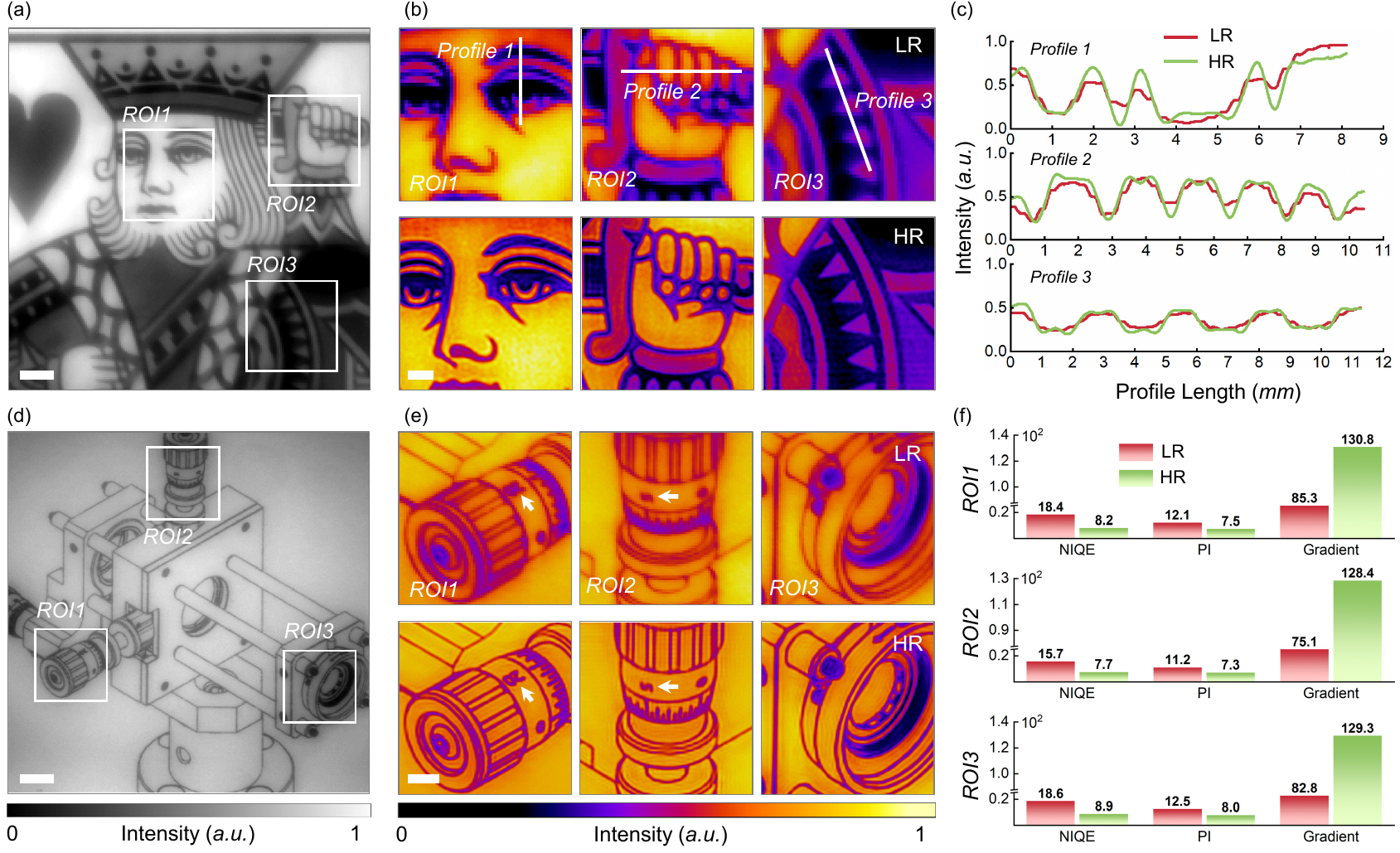}
    \caption{Experimental reconstruction of a card pattern and a CAD outline of an optical-component assembly.
    (a--c) Card-pattern overview, low- and high-resolution ROI comparisons of facial, hand, and decorative features, and intensity profiles along Profiles 1--3.
    (d--f) CAD-outline overview, ROI comparisons of adjustment-knob markings and a circular assembly, and NIQE, PI, and average-gradient measurements. Lower NIQE and PI and higher average gradient indicate improved no-reference image quality.
    Scale bars: (a,d) 5 $mm$ and (b,e) 2 $mm$.}
    \label{Fig7}
\end{figure}

Performance across different target structures was further examined using a card pattern and a CAD outline pattern of optical component assembly, as summarized in Fig.~\ref{Fig7}.
For the card pattern [Fig.~\ref{Fig7}(a)--(c)], the high-resolution regions show clearer facial features (ROI 1), hand contours (ROI 2), and decorative patterns (ROI 3) than the corresponding low-resolution regions, and moreover the associated Profiles 1-3 show sharper transitions and increased modulation.
For the CAD outline pattern of optical component assembly [Fig.~\ref{Fig7}(d)-(f)], details such as the graduated markings on the adjustment knobs and the fine structural boundaries within the three selected ROIs become more distinguishable after high-resolution reconstruction.
The image quality evaluation metrics in Fig.~\ref{Fig7}(f) is calculated from the assembly regions in Fig.~\ref{Fig7}(e), and these  metrics provide complementary quantitative comparisons.
In the ROI 1 of Fig.~\ref{Fig7}(e), NIQE decreased from 18.4 to 8.2 and PI decreases from 12.1 to 7.5, while the average gradient increased by 53.3\%, from 85.3 to 130.8.
The same directional changes are observed in ROIs 2 and 3. Together, these results are consistent with improved detail recovery across the tested targets under the specified acquisition disturbances.

\section{Conclusion}

We presented DR-MFP, a macroscopic Fourier ptychographic imaging framework that combines orientation-dependent coded-aperture modulation, hybrid iterative subpixel registration strategy, and adaptive dual-domain reconstruction.
A motorized rotating double-slit aperture generates anisotropic optical transfer functions and produces low-resolution intensity measurement data in complementary directions.
Phase-correlation initialization and simulated-annealing refinement compensate for inter-frame displacements before reconstruction, and simulated-annealing registration corrects residual shifts during the iterative updates.
The registered measurements are then combined through alternating spatial-domain intensity constraints and masked frequency-domain spectral updates with Wiener regularization.

In simulations with modeled motion perturbations, the registered reconstruction reached a PSNR of $19.93$~dB and an SSIM of $0.7256$, approaching the perturbation-free values of $19.99$~dB and $0.7572$, respectively.
For the experiments, DR-MFP achieves the resolvable line width of $49~\mu\text{m}$ from $99~\mu\text{m}$ in the low-resolution measurement over a $34~\text{cm}^{2}$ field of view only using 18 orientation-encoded raw intensity images, equivalent to a twofold increase in resolvable spatial frequency.
Finally, high-resolution experimental reconstruction results obtained with the USAF 1951 target, Siemens star target, card pattern, and CAD outline pattern of optical component assembly further show improved detail recovery under the disturbance.
We believe this method will further elevate current research efforts and applications, and DR-MFP has the potential as a tool of great optical interest by proving its value in high-throughput, dynamic measurements under extreme conditions.

\section*{Disclosures}
The authors declare no conflict of interest.

\bibliography{References}

@article{zheng2013wide,
  title={Wide-field, high-resolution Fourier ptychographic microscopy},
  author={Zheng, Guoan and Horstmeyer, Roarke and Yang, Changhuei},
journal={Nature Photonics},
  volume={7},
  number={9},
  pages={739--745},
  year={2013},
  publisher={Nature Publishing Group UK London}
}

@article{zheng2021concept,
  title={Concept, implementations and applications of Fourier ptychography},
  author={Zheng, Guoan and Shen, Cheng and Jiang, Shaowei and Song, Pengming and Yang, Changhuei},
  journal={Nature Reviews Physics},
  volume={3},
  number={3},
  pages={207--223},
  year={2021},
  publisher={Nature Publishing Group UK London}
}

@article{liang2020punching,
  title={Punching holes in light: recent progress in single-shot coded-aperture optical imaging},
  author={Liang, Jinyang},
  journal={Reports on Progress in Physics},
  volume={83},
  number={11},
  pages={116101},
  year={2020},
  publisher={IOP Publishing}
}

@article{xu2025adaptive,
  title={Adaptive aberration-corrected quantitative phase microscopy via physics-informed deep learning},
  author={Xu, Danlin and Cao, Liangcai and Sun, Hongbo},
  journal={Advanced Photonics},
  volume={7},
  number={6},
  pages={066013--066013},
  year={2025},
  publisher={Society of Photo-Optical Instrumentation Engineers}
}

@article{chen2020design,
  title={Design of a high-resolution light field miniscope for volumetric imaging in scattering tissue},
  author={Chen, Yanqin and Xiong, BO and Xue, Yujia and Jin, Xin and Greene, Joseph and Tian, Lei},
  journal={Biomedical Optics Express},
  volume={11},
  number={3},
  pages={1662--1678},
  year={2020},
  publisher={Optical Society of America}
}

@article{li2022transport,
  title={Transport of intensity diffraction tomography with non-interferometric synthetic aperture for three-dimensional label-free microscopy},
  author={Li, Jiaji and Zhou, Ning and Sun, Jiasong and Zhou, Shun and Bai, Zhidong and Lu, Linpeng and Chen, Qian and Zuo, Chao},
  journal={Light: Science \& Applications},
  volume={11},
  number={1},
  pages={154},
  year={2022},
  publisher={Nature Publishing Group UK London}
}

@article{park2018quantitative,
  title={Quantitative phase imaging in biomedicine},
  author={Park, YongKeun and Depeursinge, Christian and Popescu, Gabriel},
  journal={Nature photonics},
  volume={12},
  number={10},
  pages={578--589},
  year={2018},
  publisher={Nature Publishing Group UK London}
}

@article{li2025mpis,
  title={MPIS-IDTM: Multi-plane assisted iterative solution against scattering in intensity diffraction tomographic microscopy},
  author={Li, Jiaji and Shao, Wenjun and Li, Tianliang and Mou, Xingang},
  journal={Optics \& Laser Technology},
  volume={184},
  pages={112544},
  year={2025},
  publisher={Elsevier}
}

@article{li2019high,
  title={High-speed in vitro intensity diffraction tomography},
  author={Li, Jiaji and Matlock, Alex and Li, Yunzhe and Chen, Qian and Zuo, Chao and Tian, Lei},
  journal={Advanced Photonics},
  volume={1},
  number={6},
  pages={066004--066004},
  year={2019},
  publisher={Society of Photo-Optical Instrumentation Engineers}
}

@inproceedings{wang2020computational,
  title={A computational super-resolution technique based on coded aperture imaging},
  author={Wang, Bowen and Zuo, Chao and Sun, Jiasong and Hu, Yan and Zhang, Linfei},
  booktitle={Computational Imaging V},
  volume={11396},
  pages={55--63},
  year={2020},
  organization={SPIE}
}

@article{zhou2025high,
  title={High-speed 4D fluorescence light field tomography of whole freely moving organisms},
  author={Zhou, Kevin C and Cook, Clare and Chakraborty, Archan and Bagwell, Jennifer and J{\"o}nsson, Joakim and Lee, Kyung Chul and Yang, Xi and Xu, Shiqi and Balla, Ramana and Kolar, Kushal and others},
  journal={Optica},
  volume={12},
  number={5},
  pages={674--684},
  year={2025},
  publisher={Optica Publishing Group}
}

@article{lohmann1996space,
  title={Space--bandwidth product of optical signals and systems},
  author={Lohmann, Adolf W and Dorsch, Rainer G and Mendlovic, David and Zalevsky, Zeev and Ferreira, Carlos},
  journal={Journal of the Optical Society of America A},
  volume={13},
  number={3},
  pages={470--473},
  year={1996},
  publisher={Optical Society of America}
}

@article{park2021review,
  title={Review of bio-optical imaging systems with a high space-bandwidth product},
  author={Park, Jongchan and Brady, David J and Zheng, Guoan and Tian, Lei and Gao, Liang},
  journal={Advanced photonics},
  volume={3},
  number={4},
  pages={044001--044001},
  year={2021},
  publisher={Society of Photo-Optical Instrumentation Engineers}
}

@article{yang2022experimental,
  title={Experimental study on the exploration of camera scanning reflective Fourier ptychography technology for far-field imaging},
  author={Yang, Mingyang and Fan, Xuewu and Wang, Yuming and Zhao, Hui},
  journal={Remote Sensing},
  volume={14},
  number={9},
  pages={2264},
  year={2022},
  publisher={MDPI}
}

@article{wang2022snapshot,
  title={Snapshot ptychography on array cameras},
  author={Wang, Chengyu and Hu, Minghao and Takashima, Yuzuru and Schulz, Timothy J and Brady, David J},
  journal={Optics Express},
  volume={30},
  number={2},
  pages={2585--2598},
  year={2022},
  publisher={Optica Publishing Group}
}

@article{tian2014multiplexed,
  title={Multiplexed coded illumination for Fourier Ptychography with an LED array microscope},
  author={Tian, Lei and Li, Xiao and Ramchandran, Kannan and Waller, Laura},
  journal={Biomedical Optics Express},
  volume={5},
  number={7},
  pages={2376--2389},
  year={2014},
  publisher={Optical Society of America}
}

@article{tang2026toward,
  title={Toward robust macroscopic Fourier ptychography: Feature-domain optimization for coupled error suppression},
  author={Tang, Miaomiao and Feng, Yunpeng and Cheng, Haobo and Zhang, Xiaowei and Zhao, Xu and Gao, Kun},
  journal={Optics and Lasers in Engineering},
  volume={196},
  pages={109428},
  year={2026},
  publisher={Elsevier}
}

@article{don2016compressive,
  title={Compressive imaging via a rotating coded aperture},
  author={Don, Michael L and Fu, Chen and Arce, Gonzalo R},
journal={Applied Optics},
  volume={56},
  number={3},
  pages={B142--B153},
  year={2016},
  publisher={Optical Society of America}
}

@article{sun2024image,
  title={Image fusion for the novelty rotating synthetic aperture system based on vision transformer},
  author={Sun, Yu and Zhi, Xiyang and Jiang, Shikai and Fan, Guanghua and Yan, Xu and Zhang, Wei},
journal={Information Fusion},
  volume={104},
  pages={102163},
  year={2024},
  publisher={Elsevier}
}

@article{jiang2023long,
  title={Long-range Fourier ptychographic imaging of the dynamic object with a single camera},
  author={Jiang, Runbo and Shi, Dongfeng and Wang, Yingjian},
  journal={Optics Express},
  volume={31},
  number={21},
  pages={33815--33829},
  year={2023},
  publisher={Optica Publishing Group}
}

@article{you2025solid,
  title={Solid-state far-field macroscopic Fourier ptychographic imaging via programmable illumination with spatial light modulator},
  author={You, Di and Ren, Ge and Ma, Haotong},
  journal={Optics Express},
  volume={33},
  number={11},
  pages={24060--24071},
  year={2025},
  publisher={Optica Publishing Group}
}

@article{liu2024transformed,
  title={Transformed pupil-function misalignment calibration strategy for Fourier ptychographic microscopy},
  author={Liu, Hongnian and Xu, Tingfa and Chen, Yiwen and Wang, Yuncheng and Li, Jianan},
  journal={Optics Express},
  volume={32},
  number={7},
  pages={11429--11446},
  year={2024},
  publisher={Optica Publishing Group}
}

@article{chen2025uncertainty,
  title={Uncertainty-aware Fourier ptychography},
  author={Chen, Ni and Wu, Yang and Tan, Chao and Cao, Liangcai and Wang, Jun and Lam, Edmund Y},
  journal={Light: Science \& Applications},
  volume={14},
  number={1},
  pages={236},
  year={2025},
  publisher={Nature Publishing Group UK London}
}

@article{nir2019possible,
  title={A possible advantage of telescopes with a noncircular pupil},
  author={Nir, Guy and Zackay, Barak and Ofek, Eran O},
  journal={The Astronomical Journal},
  volume={158},
  number={2},
  pages={70},
  year={2019},
  publisher={The American Astronomical Society}
}

@article{desai2024resolution,
  title={Resolution-enhanced imaging by interferenceless coded aperture correlation holography with two competing methods of phase mask synthesis},
  author={Desai, Jawahar Prabhakar and Rosen, Joseph},
  journal={Optics and Lasers in Engineering},
  volume={174},
  pages={107988},
  year={2024},
  publisher={Elsevier}
}

@article{guizar2008efficient,
  title={Efficient subpixel image registration algorithms},
  author={Guizar-Sicairos, Manuel and Thurman, Samuel T and Fienup, James R},
journal={Optics Letters},
  volume={33},
  number={2},
  pages={156--158},
  year={2008},
  publisher={Optical Society of America}
}

@article{reddy1996fft,
  title={An FFT-based technique for translation, rotation, and scale-invariant image registration},
  author={Reddy, B Srinivasa and Chatterji, Biswanath N},
journal={IEEE Transactions on Image Processing},
  volume={5},
  number={8},
  pages={1266--1271},
  year={1996},
  publisher={IEEE}
}

@article{mittal2012making,
  title={Making a “completely blind” image quality analyzer},
  author={Mittal, Anish and Soundararajan, Rajiv and Bovik, Alan C},
journal={IEEE Signal Processing Letters},
  volume={20},
  number={3},
  pages={209--212},
  year={2012},
  publisher={IEEE}
}

@article{li2024noise,
  title={A noise-robust blind deblurring algorithm with wavelet-enhanced diffusion model for optical remote sensing images},
  author={Li, Zhiyuan and Li, Jie and Zhang, Yueting and Guo, Jiayi and Wu, Yirong},
  journal={IEEE Journal of Selected Topics in Applied Earth Observations and Remote Sensing},
  volume={17},
  pages={16236--16254},
  year={2024},
  publisher={IEEE}
}

@article{jiang2021resolution,
  title={Resolution-enhanced parallel coded ptychography for high-throughput optical imaging},
  author={Jiang, Shaowei and Guo, Chengfei and Song, Pengming and Zhou, Niyun and Bian, Zichao and Zhu, Jiakai and Wang, Ruihai and Dong, Pei and Zhang, Zibang and Liao, Jun and others},
  journal={ACS Photonics},
  volume={8},
  number={11},
  pages={3261--3271},
  year={2021},
  publisher={ACS Publications}
}

@article{liu2021coded,
  title={Coded-aperture broadband light field imaging using digital micromirror devices},
  author={Liu, Jingdan and Zaouter, Charlotte and Liu, Xianglei and Patten, Shunmoogum A and Liang, Jinyang},
  journal={Optica},
  volume={8},
  number={2},
  pages={139--142},
  year={2021},
  publisher={Optical Society of America}
}

@article{wu2025wavelet,
  title={Wavelet-Forward Family Enabling Stitching-Free Full-Field Fourier Ptychographic Microscopy},
  author={Wu, Hao and Wang, Jiacheng and Pan, Haoyu and Lyu, Jifu and Zhang, Shuhe and Zhou, Jinhua},
  journal={Laser \& Photonics Reviews},
  volume={19},
  number={3},
  pages={2401183},
  year={2025},
  publisher={Wiley Online Library}
}

@article{tang2023highly,
  title={Highly robust spatiotemporal wavefront prediction with a mixed graph neural network in adaptive optics},
  author={Tang, Ju and Wu, Ji and Zhang, Jiawei and Zhang, Mengmeng and Ren, Zhenbo and Di, Jianglei and Hu, Liusen and Liu, Guodong and Zhao, Jianlin},
  journal={Photonics Research},
  volume={11},
  number={11},
  pages={1802--1813},
  year={2023},
  publisher={Chinese Laser Press and Optica Publishing Group}
}

@article{zhang2021fast,
  title={Fast digital refocusing and depth of field extended Fourier ptychography microscopy},
  author={Zhang, Shaohui and Zhou, Guocheng and Zheng, Chuanjian and Li, Tong and Hu, Yao and Hao, Qun},
  journal={Biomedical Optics Express},
  volume={12},
  number={9},
  pages={5544--5558},
  year={2021},
  publisher={Optical Society of America}
}

@article{zheng2024single,
  title={Single-shot Fourier ptychographic microscopy with isotropic lateral resolution via polarization-multiplexed LED illumination},
  author={Zheng, Chuanjian and Zhang, Shaohui and Liu, Siying and Yang, Delong and Hao, Qun},
journal={Biomedical Optics Express},
  volume={15},
  number={2},
  pages={672--686},
  year={2024},
  publisher={Optica Publishing Group}
}

@article{sun2023unsupervised,
  title={Unsupervised adaptive coded illumination Fourier ptychographic microscopy based on a physical neural network},
  author={Sun, Ruiqing and Yang, Delong and Hu, Yao and Hao, Qun and Li, Xin and Zhang, Shaohui},
journal={Biomedical Optics Express},
  volume={14},
  number={8},
  pages={4205--4216},
  year={2023},
  publisher={Optica Publishing Group}
}

@article{cui2024uniform,
  title={Uniform-sampling foveated Fourier single-pixel imaging},
  author={Cui, Huan and Cao, Jie and Zhang, Haoyu and Zhou, Chang and Yao, Haifeng and Hao, Qun},
  journal={Optics \& Laser Technology},
  volume={179},
  pages={111249},
  year={2024},
  publisher={Elsevier}
}

@article{zhang2022end,
  title={End-to-end snapshot compressed super-resolution imaging with deep optics},
  author={Zhang, Bo and Yuan, Xin and Deng, Chao and Zhang, Zhihong and Suo, Jinli and Dai, Qionghai},
  journal={Optica},
  volume={9},
  number={4},
  pages={451--454},
  year={2022},
  publisher={Optica Publishing Group}
}

@article{jiang2023spatial,
  title={Spatial-and Fourier-domain ptychography for high-throughput bio-imaging},
  author={Jiang, Shaowei and Song, Pengming and Wang, Tianbo and Yang, Liming and Wang, Ruihai and Guo, Chengfei and Feng, Bin and Maiden, Andrew and Zheng, Guoan},
journal={Nature Protocols},
  volume={18},
  number={7},
  pages={2051--2083},
  year={2023},
  publisher={Nature Publishing Group UK London}
}

@article{song2022synthetic,
  title={Synthetic aperture ptychography: coded sensor translation for joint spatial-Fourier bandwidth expansion},
  author={Song, Pengming and Jiang, Shaowei and Wang, Tianbo and Guo, Chengfei and Wang, Ruihai and Zhang, Terrance and Zheng, Guoan},
  journal={Photonics Research},
  volume={10},
  number={7},
  pages={1624--1632},
  year={2022},
  publisher={Chinese Laser Press and Optica Publishing Group}
}

@article{guo2021bypassing,
  title={Bypassing the resolution limit of diffractive zone plate optics via rotational Fourier ptychography},
  author={Guo, Chengfei and Jiang, Shaowei and Song, Pengming and Bian, Zichao and Wang, Tianbo and Hoveida, Pouria and Shao, Xiaopeng},
  journal={Optics Communications},
  volume={493},
  pages={127031},
  year={2021},
  publisher={Elsevier}
}

@article{gao2022resolution,
  title={Resolution enhancement of digital holographic microscopy via synthetic aperture: a review},
  author={Gao, Peng and Yuan, Caojin},
  journal={Light: Advanced Manufacturing},
  volume={3},
  number={1},
  pages={105--120},
  year={2022},
  publisher={Light: Advanced Manufacturing}
}

@article{zhou2025turbfpnet,
  title={TurbFPNet: neural far-field turbulent Fourier ptychography with a camera array},
  author={Zhou, Rui and Guo, Yinghui and Zhang, Qi and Pu, Mingbo and Lu, Yuran and Shang, Yingjie and Li, Xiaoyin and Zhang, Fei and Xu, Mingfeng and Luo, Xiangang},
  journal={Optica},
  volume={12},
  number={7},
  pages={1068--1078},
  year={2025},
  publisher={Optica Publishing Group}
}

@article{chae2026pupil,
  title={Pupil plane multiplexing for vectorial Fourier ptychography},
  author={Chae, Hyesuk and Lee, Kyungwon and Kang, Yong Guk and Yoon, Hansol and Lee, Kyung Chul and Lee, Seung Ah},
  journal={Laser \& Photonics Reviews},
  volume={20},
  number={9},
  pages={e02183},
  year={2026},
  publisher={Wiley Online Library}
}

@article{zhou2023aberration,
  title={Aberration Modeling in Deep Learning for Volumetric Reconstruction of Light-Field Microscopy},
  author={Zhou, You and Jin, Zhouyu and Zhao, Qianhui and Xiong, Bo and Cao, Xun},
  journal={Laser \& Photonics Reviews},
  volume={17},
  number={10},
  pages={2300154},
  year={2023},
  publisher={Wiley Online Library}
}

@article{li2018quantitative,
  title={Quantitative phase microscopy for cellular dynamics based on transport of intensity equation},
  author={Li, Ying and Di, Jianglei and Ma, Chaojie and Zhang, Jiwei and Zhong, Jinzhan and Wang, Kaiqiang and Xi, Teli and Zhao, Jianlin},
  journal={Optics Express},
  volume={26},
  number={1},
  pages={586--593},
  year={2018},
  publisher={Optical Society of America}
}

@article{wu2022resolution,
  title={Resolution enhancement of long-range imaging with sparse apertures},
  author={Wu, Jiachen and Yang, Feng and Cao, Liangcai},
  journal={Optics and Lasers in Engineering},
  volume={155},
  pages={107068},
  year={2022},
  publisher={Elsevier}
}

@article{zhang2025whole,
  title={Whole-field, high-resolution Fourier ptychography with neural pupil engineering},
  author={Zhang, Shuhe and Cao, Liangcai},
  journal={Optica},
  volume={12},
  number={10},
  pages={1615--1624},
  year={2025},
  publisher={Optica Publishing Group}
}

\end{spacing}
\end{document}